\documentclass[11pt]{article}
\usepackage[utf8]{inputenc}
\usepackage{amsmath,amssymb}
\usepackage{graphicx}
\usepackage[a4paper,margin=2.5cm]{geometry}
\usepackage{setspace}
\usepackage{longtable,booktabs,array,calc}
\usepackage[hidelinks]{hyperref}
\usepackage{xurl}
\usepackage[super,sort&compress,comma]{natbib}

\begin{document}
\begin{titlepage}
\begin{center}{\LARGE Costs and climate impacts of community microgrids across Asia and the Pacific}\end{center}\vspace{1em}

Moslem Uddin$^{a,*}$, Huadong Mo$^{b}$, and Daoyi Dong$^{c}$


$^{a}$ School of Engineering and Technology, 
The University of New South Wales, 
Canberra, ACT 2610, Australia.

$^{b}$ School of Systems and Computing, 
The University of New South Wales, 
Canberra, ACT 2610, Australia.

$^{c}$ Australian Artificial Intelligence Institute, 
Faculty of Engineering and Information Technology, 
University of Technology Sydney, 
Sydney, NSW 2007, Australia.

%
%
%
%
%

\end{titlepage}
\section*{Abstract}
Community microgrids are a main route to electricity access and diesel
displacement in Asia and the Pacific, but evidence on their realised
performance is fragmented. This study compiles 108 source-traced records
from 21 countries and territories and links 69 geolocated sites to a
probabilistic climate-risk simulation. Programmes delivered a median
0.46 of planned systems (95\% confidence interval 0.40--0.48; seven records,
five countries) and finished a median 19.5 months late, while real capital
cost stayed within revised budgets. In a cost model built from sourced
parameters, lower-than-planned demand accounts for 73\% (49--93\%) of
the rise in cost per kilowatt-hour sold. With global flood maps,
modelled expected annual climate damage rises by 110\% (35--227\%) by
2050 under a high-emissions scenario, yet averages below 0.096\% of
capital per year and is concentrated at a few flood-exposed sites.
Concessional finance lowers risk-adjusted electricity cost by 34\%, far
more than physical resilience measures change it.

\clearpage
Small renewable-based grids that serve villages, outer islands and
provincial towns have become a mainstream instrument of electrification
policy. The World Bank's Energy Sector Management Assistance Program
(ESMAP) estimates that mini grids could serve hundreds of millions of
people by 2030 \cite{esmap2022minigrids}. On Pacific islands, where
imported fossil fuel makes electricity expensive
\cite{weir2018pacific}, and on remote islands across South and
Southeast Asia, community microgrids also displace diesel generation.
Multilateral and bilateral donors have financed hundreds of these
systems through concessional loans and grants, and each was appraised
against projected costs, connections, energy delivery and emission
savings.

How these projects perform after commissioning is much less clear.
Programme evaluations report that many mini grids operate below
expectations because demand is lower and operating costs higher than
projected \cite{peters2019minigrids, duthie2024indonesia}, and that
institutional and financial weaknesses limit the sustainability of
off-grid systems \cite{bhattacharyya2016minigrid, feron2016offgrid}.
Well-run community systems also exist \cite{katre2019community}.
However, this evidence comes from single programmes or single
developers. 
Studies of large electricity infrastructure document systematic cost
overruns \cite{sovacool2014overruns, ansar2014dams, flyvbjerg2014megaprojects},
whereas it is not known whether small community-scale systems follow
the same pattern.
Natural hazards are a major source of infrastructure disruption
\cite{hallegatte2019lifelines}, and flood exposure is concentrated in
South and East Asia \cite{rentschler2022flood}. Climate-risk studies
of infrastructure have examined transport networks and large island
grids \cite{koks2019infrastructure, kwasinski2019maria, bennett2021hurricane}.
However, evidence that links the realised performance of community
microgrids to their exposure to tropical cyclones, floods and heat is
scarce.
Finally, the cost of
capital is known to shape the cost of renewable electricity in
developing economies \cite{steffen2020coc, agutu2022finance}, however, its
weight relative to climate-risk adjustments has not been quantified for
these systems.

To address these gaps, this study presents a multi-programme ex-post assessment of community microgrids in Asia and the Pacific, based on 108 source-traced records from 21 countries and territories. Each value was taken from completion reports, validation reports or independent evaluations and traced to a specific page or table. Realised capital cost, delivered scope, timing, energy savings and emission savings are compared with ex-ante projections across programmes and developers, and the gaps are examined against financing terms, demand, operating model, remoteness and hardware cost. In addition, 69 geolocated sites were linked to tropical-cyclone tracks, flood maps and downscaled temperature projections in a probabilistic hazard-fragility simulation, giving the first estimate of expected damage and lost service for these systems under present conditions and in 2050. Finance and resilience scenarios were then evaluated on a representative system to compare the effect of the cost of capital with that of climate-risk adjustments.

\hypertarget{results}{%
\section*{Results}\label{results}}

\hypertarget{a-traceable-ex-post-record-of-community-microgrids}{%
\section*{A traceable ex-post record of community
microgrids}\label{a-traceable-ex-post-record-of-community-microgrids}}

The database holds 108 records (86 sites and 22 programmes) from 21
countries and territories: 42 in the Pacific, 40 in Southeast Asia and
26 in South Asia (Fig. 1). The 1,078 recorded values cite 93 logged
sources. A seeded audit re-read a random 10\% of the records in the full
source documents and found no unconfirmed value (Methods). The records
contain 82 planned--realised pairs, but no single metric has more than
18 (Extended Data Fig. 1). Availability or uptime (reported by zero 
records), realised cost per kilowatt-hour (0) and project-level cost of
capital (1) are almost entirely missing, and these gaps define what can
be estimated. The sample is a structured compilation of the evaluated,
publicly disclosed donor portfolio; private systems, including India's
private mini-grid sector, and government-budget programmes are
under-represented. The estimates below therefore describe that portfolio
rather than all microgrids in the region.

\hypertarget{delivery-falls-short-on-scope-and-time-but-not-on-revised-budgets}{%
\section*{Delivery falls short on scope and time but not on revised
budgets}\label{delivery-falls-short-on-scope-and-time-but-not-on-revised-budgets}}

The clearest gap is in delivered scope. Programmes delivered a median
0.46 of the systems they planned (95\% confidence interval (CI)
0.40--0.48; n = 7 records in five countries; Fig. 2a), and four records reported zero delivery against at least one planned output. The shortfall persists
when records relying on secondary sources are excluded (0.46), when
zero-delivery records are dropped (0.47) and when values are collapsed
to one per programme (0.46; Extended Data Fig. 2). With seven records the
paired test does not survive correction for multiple metrics
(Holm-adjusted p = 0.38), so the estimate is reported as moderate rather
than conclusive evidence. Completion took a median 19.5 months longer
than planned (11.5--25.5; n = 12, seven countries; Fig. 2c), and the
country-cluster interval (10.0--35.0) excludes zero.

Unit budgets, in contrast, held. Real capital cost was a median 0.87 of
the latest approved estimate (record-level CI 0.79--1.20;
country-cluster CI 0.78--0.94; n = 8, four countries; Fig. 2b), and six of eight
records came in below plan. Installed solar photovoltaic (PV) capacity
matched its targets (1.03, 1.00--1.43; n = 17, five countries), and this
held when each country was left out in turn (1.02--1.24). This pattern
differs from the large overruns reported for large electricity
infrastructure \cite{sovacool2014overruns, ansar2014dams}. 
Part of the difference lies in the reference point. Plans are measured against the latest approved estimate rather than the original appraisal. Tonga's outer-island programme, for example, cost 3.2 times its originally appraised amount, because additional financings expanded its scope.
Within the same records,
capital cost per unit of delivered output (installed capacity or
connections) was close to plan (median 1.08, 0.59--1.25; n = 8, four
countries), and four of the eight delivered more output than planned. The
budget result therefore does not reflect scope cuts within these
records; the shortfall in systems delivered comes from other programmes.

Other outcomes are too thinly reported for firm conclusions. Connections
reached a median 0.86 of plan (n = 12, six countries), but the
country-cluster interval includes parity and leave-one-country-out
medians range from 0.33 to 0.86. Among commissioned or cancelled sites
of known status, 14\% were not fully operational at the latest report
(6--27\%; n = 49), falling to 5\% when one Indonesian grant programme is
excluded. Economic returns fell a median 7.7 percentage points below
appraisal in the four programmes that report both values. Recomputed on a
common emission-factor basis, realised abatement was 0.73 times the
projection in Tonga, 1.26 in Kiribati and 2.56 at Thinadhoo, Maldives
(one record each; Supplementary Table 5). Breakdowns by subregion,
technology, ownership, size and commissioning cohort are descriptive
because most groups are small (Extended Data Fig. 3).

\hypertarget{lower-than-planned-demand-is-associated-with-most-of-the-cost-gap}{%
\section*{Lower-than-planned demand is associated with most of the
cost
gap}\label{lower-than-planned-demand-is-associated-with-most-of-the-cost-gap}}

The evaluations themselves most often attribute shortfalls to
procurement and implementation problems (nine of twenty programmes), followed
by demand shortfall (7) and grid encroachment (5; Fig. 3d). A regression
of the log delivery gap on operating model, remoteness and commissioning
year explains 0.69 of the variance (n = 21 records, six countries), and
operating model accounts for a Shapley--Owen R\textsuperscript{2} of 0.47 (0.00--0.78;
Fig. 3a). This association is not robust. No coefficient is
distinguishable from zero under the wild cluster bootstrap (smallest p =
0.13; Fig. 3b), the explained variance falls to 0.34 when the single
Indonesian programme is removed, and a model with imputed covariates (n
= 34, 11 countries) finds no significant term either (smallest p = 0.19;
Extended Data Fig. 4). Financing terms, realised demand and hardware
prices are reported for too few records (1, 2 and none, respectively) to
enter the regression. The site-level data therefore cannot separate the
mechanisms statistically.

A structural decomposition fills part of this gap. In a cost identity
for a representative 250-kilowatt-peak solar--battery mini grid, built
only from sourced parameter ranges, cost per kilowatt-hour sold rises
from 0.43 US dollars in the appraisal case to 1.55 US dollars when
demand, capital cost and battery life take their documented realised
values. Lower-than-planned demand accounts for 73\% of this rise
(49--93\%), higher capital cost for 19\% (1--39\%) and shorter battery
life for 8\% (Fig. 3c). If concessional finance is also lost, financing
accounts for 27\% of a larger gap and demand for 50\%. The realised-case
values come from documented records: demand from Myanmar's national
electrification programme, capital cost from Bangladeshi systems and
battery life from ESMAP benchmarks. 
The demand range rests on a single programme, so the shares are indicative and conditional on the model, not estimated causal effects.
They agree, however, with the
global sensitivity analysis below and with the evaluations that cite
optimistic demand projections
\cite{peters2019minigrids, duthie2024indonesia}.

\hypertarget{climate-damage-is-small-on-average-and-concentrated-at-a-few-sites}{%
\section*{Climate damage is small on average and concentrated at a few
sites}\label{climate-damage-is-small-on-average-and-concentrated-at-a-few-sites}}

Across 69 geolocated sites in 15 countries, modelled expected annual
damage (EAD) from cyclone wind and flooding averages 0.036\% of capital
per year at baseline (P5--P95 across epistemic draws 0.025--0.053\%) and
0.073\% (0.060--0.096\%) by 2050 under the high-emissions shared
socioeconomic pathway SSP5-8.5 (Fig. 4a). Expected lost service, a model
output that cannot be validated because no record reports uptime, rises
from 0.10 to 0.18 days per year. Under SSP5-8.5 the mean EAD increases
by 110\% (35--227\%); under the intermediate pathway SSP2-4.5 the
increase of 34\% has an interval that includes zero (Fig. 4c). Warming
reduces PV output at the median site by 0.4\% under SSP5-8.5.

Damage is concentrated. The five highest-damage sites carry 69\% of 2050
EAD, and one inland Myanmar village (MMR-006) reaches 1.93\% of capital
per year because its riverine flood map is dry at baseline but flooded
in 2050. Without that site the 2050 increase is 37\%, and with the
multi-model median riverine projection it is 46\%. The Southeast Asian
increase (303\%; n = 22 sites) reflects the same site. Cyclone wind
dominates damage at Pacific and Philippine sites (Extended Data Fig. 5).

These levels are conditional on two model choices (Extended Data Figs. 6
and 7). First, the wind fragility curves come from the United States and
the Caribbean \cite{ceferino2023solar, darestani2019poles}; for Cyclone
Gita in Tonga the transferred pole curve predicts 26\% failure where
about half of low-voltage poles were reported damaged, and a curve
calibrated to Gita raises 2050 EAD by 54\%. Second, the global flood
maps are too coarse to resolve atolls or riverbanks; taking the maximum
depth in a 3\ensuremath{\times}3-pixel window multiplies mean EAD by 11 and raises the
worst site to 9.7\% per year. In cost terms, climate damage raises the
risk-adjusted cost of electricity by 1.0\% on average and by up to 19\%
at a single site with point depths, but by 7.7\% on average and up to
98\% with the 3\ensuremath{\times}3 depths. The averages above are therefore lower bounds
for wind damage and depend strongly on flood-map resolution, while the
concentration of risk at a few flood-exposed sites holds under every
variant.

\hypertarget{finance-moves-costs-more-than-resilience-measures}{%
\section*{Finance moves costs more than resilience
measures}\label{finance-moves-costs-more-than-resilience-measures}}

The scenarios apply to a representative system modelled on a private
Bangladeshi mini grid; Pacific utility island grids have different cost
structures, so the results compare scenarios rather than predict site
costs. For this system, exposed to the simulated hazards of each site,
the risk-adjusted cost of electricity under commercial finance is 0.89
US dollars per kilowatt-hour in 2050 under SSP5-8.5 (P5--P95 0.60--1.23;
Fig. 5a). Concessional terms of the kind used by Bangladesh's
Infrastructure Development Company Limited (IDCOL) lower it to 0.60 US
dollars per kilowatt-hour (34\% lower; paired reduction 0.29, P5--P95
0.21--0.41), and a 1\% multilateral loan has a similar effect (33\%
lower). The cost of each tonne of CO\textsubscript{2} avoided relative to diesel
generation falls from 465 to 108 US dollars (Fig. 5c). These reductions
follow from the assumed financing terms, not from observed outcomes of
concessional programmes. Resilience measures move cost much less. Across
all sites, storm hardening plus equipment elevation reduces EAD by 45\%
but raises risk-adjusted cost by 2.1\%. 
Expected damage is small relative to the annualised cost of capital, so the avoided losses do not offset the added investment.

The picture changes at the most exposed sites. For the highest-risk 10\%
of sites (n = 7), elevating powerhouse equipment to the 100-year flood
depth reduces EAD by 48\% and lost service days by 41\% for a 0.4\%
change in risk-adjusted cost (Fig. 5b), although the cost of elevation
is an assumption. Under the coarser 3\ensuremath{\times}3-pixel flood depths, elevation
removes 95\% of mean EAD. Parametric insurance priced at
catastrophe-bond loadings raises cost at these sites by 10.3\%; any
premium loading above one raises expected cost, so the value of
insurance lies in liquidity after rare disasters, which an expected-cost
metric does not capture.

Global sensitivity analysis confirms this ranking (Fig. 6). At a
cyclone-exposed island site and the most flood-exposed site, demand
realisation has a total-order Sobol index of 0.78--0.79 for
risk-adjusted cost, followed by capital cost (up to 0.11) and operating
cost (up to 0.12). All hazard and fragility parameters together have a
total-order index of at most 0.001 (95\% confidence half-widths below
0.031; Extended Data Fig. 8). Within the parameter ranges varied here,
the cost of electricity from these systems depends far more on how much
energy is sold and on what the capital costs than on hazard parameters.
This analysis does not cover structural choices such as flood-map
resolution, which matter at the most exposed sites (Extended Data Fig.
7). The ranking of finance against resilience measures holds at
baseline, under both pathways and in every subregion (Extended Data Fig.
9).

\hypertarget{discussion}{%
\section*{Discussion}\label{discussion}}

The ex-post record shows community microgrids in Asia and the Pacific
missing their plans in a different way from large power projects. Where
cost and output are both reported, total and unit capital costs stayed
close to the latest approved plans, while other programmes built fewer
systems than planned and finished later. For financiers and donors, this
means that unit-cost benchmarks alone overstate programme performance;
appraisal and results frameworks should also track delivered scope
against the original commitment and the time to commissioning.

The cost analysis points to demand as the main lever on the cost of
energy sold. Lower-than-planned consumption is associated with most of
the modelled rise in cost per kilowatt-hour, and demand dominates the
variance of risk-adjusted cost. This agrees with experimental and
programme evidence from other regions that household consumption after
connection is often low
\cite{lee2020rural, duthie2024indonesia, blimpo2019access}. Regulators
and developers could reduce this risk by basing tariffs and system sizes
on measured rather than projected demand, and by pairing systems with
productive-use programmes, although this study does not test such
interventions.

Finance is the second lever. Concessional terms lower risk-adjusted cost
by 34\%, consistent with evidence that financing conditions strongly
affect the cost of renewable electricity \cite{egli2018financing} and
that the cost of capital is higher in developing economies
\cite{steffen2020coc, schmidt2014derisking, agutu2022finance}. By
comparison, climate damage under current global flood maps adds little
to the cost of a typical system, and blanket hardening does not pay for
itself. Adaptation funding is better targeted at the small number of
sites whose flood exposure dominates portfolio risk; elevating equipment
there is inexpensive and reduces both damage and outages, and site flood
surveys would show where it is needed. Insurance raises expected cost
and is better judged by its value for liquidity after rare events.

These conclusions have clear limits. The database reflects evaluated,
donor-financed projects; private and government-budget systems are
under-represented, and the direction of selection bias cannot be signed,
because troubled programmes may attract evaluation while failed private
systems leave no public record. Planned values also depend on which
appraisal is taken as the plan. Pairs per metric are few and clustered within programmes, so the performance-gap estimates are moderate evidence and the mechanism regressions are descriptive. The decomposition and scenarios use a
single representative system rather than project-level cost data.
The hazard model has several limitations. It transfers fragility curves from the United States and under-predicts the only available validation event. Its flood maps are too coarse to resolve atolls, and cyclone changes are scaled from a global assessment that does not account for track shifts. The model also lacks fragility functions for batteries and generators, as well as a model of battery degradation under heat. Damage estimates should therefore be read as conditional on these inputs and, for wind, as lower bounds.
No record reports uptime, so lost service days are modelled, not
observed. Utility monitoring data on availability, generation, fuel use
and costs, post-disaster damage records and appraisal financial models
would resolve most of these gaps (Supplementary Note 6). The same
appraisal and financing questions arise for mini-grid programmes in
sub-Saharan Africa \cite{peters2019minigrids, agutu2022finance}, where
the approach used here could be applied. Until such data are disclosed,
the evidence supports a cautious but practical conclusion: microgrid
programmes in the region keep to their revised budgets, deliver less and
later than planned, and depend more on demand and finance than on the
hazards most of them face.

\section*{Methods}
\hypertarget{scope-and-unit-of-analysis}{%
\subsection*{Scope and unit of
analysis}\label{scope-and-unit-of-analysis}}

This study covers community microgrids in South Asia, Southeast Asia and
the Pacific: village and outer-island mini grids, provincial-centre mini
grids and small isolated island grids with renewable generation.
Grid-extension programmes, stand-alone solar-home-system programmes and
large island grids are excluded (Supplementary Note 1). A record is
either a \emph{site} (one system, or one grant portfolio reported only
in aggregate) or a \emph{programme} (outcomes reported only for the
portfolio). A programme record enters a pooled statistic only when none
of its sites carries the same planned--realised pair. System sizing and
dispatch are not modelled; engineering quantities are taken as reported.

\hypertarget{sources-and-extraction}{%
\subsection*{Sources and extraction}\label{sources-and-extraction}}

Documents that state appraisal and completion values side by side were
prioritised. 
These comprise Asian Development Bank completion and validation reports and appraisal documents, and World Bank Implementation Completion and Results Reports. The World Bank reports were retrieved systematically through its Documents and Reports interface, covering every energy or electrification report in the study countries. Further sources were Global Environment Facility terminal evaluations, the Millennium Challenge Corporation endline evaluation for Indonesia, bilateral reviews, utility reports and peer-reviewed ex-post studies \cite{duthie2024indonesia, katre2019community}.
The 93 sources are
listed in Supplementary Table 1, and documents screened but not used are
listed with reasons in Supplementary Note 1.

Each value was recorded once in a long-format database, together with its source identifier, a page or table locator and an explanatory note. The database is compiled by a single curation script, so every value can be traced to its source and reviewed in code. ``Planned'' denotes the most recent target officially approved by the funding agency, including any formal revisions made during implementation. Where a target was revised, the original appraisal value is retained for robustness analysis. No values were imputed at any stage; missing values remain missing, and derived quantities, such as delays and unit conversions, are labelled as derived. Before analysis, every input table was checked for schema, units, value ranges, duplicates and completeness of source attribution. The number of records and countries available for each analysis is reported in Supplementary Table 2.

\textbf{Source audit.} 
A seeded random sample of 11 records (84 values) was re-checked against the full source documents. Of these values, 77 matched exactly, three matched after a page locator was corrected and four matched with a qualification already recorded in the database: an upper bound, an inferred grant status, an assumed price year and a noted source conflict. No value was found to be incorrect. The audit log is provided with the data (see Data availability).

\hypertarget{harmonisation}{%
\subsection*{Harmonisation}\label{harmonisation}}

Costs are expressed in constant 2024 US dollars,

\[C^{2024}_{i}=C^{\mathrm{USD}}_{i,t}\,\frac{D_{2024}}{D_{t}}, \tag{1}\]

where \(t\) is the price year and \(D\) is the US gross domestic product
deflator. The US consumer price index is used as a robustness check.
Local-currency amounts use the US-dollar equivalent stated in the
source, otherwise the World Bank official period-average exchange rate
for the price year. Remoteness is the great-circle distance from a site
to the national capital. Coordinates come from GeoNames, Wikipedia
infoboxes or reviewed OpenStreetMap matches; each is a logged source
with a recorded precision. Operating status at the latest report is
coded deterministically as operational, sub-optimal, non-operational,
not yet commissioned, cancelled or unknown.

\hypertarget{performance-gap-rq1}{%
\subsection*{Performance gap}\label{performance-gap-rq1}}

For metric \(m\) of record \(i\) with planned value \(P_{im}\) and
realised value \(A_{im}\), the gap is

\[r_{im}=\frac{A_{im}}{P_{im}}\ \text{(quantities)},\qquad \delta_{im}=A_{im}-P_{im}\ \text{(shares and rates, in percentage points)}. \tag{2}\]

The ratio metrics are capital cost, installed PV, wind, battery and
hydropower capacity, energy delivered, diesel displaced, CO\textsubscript{2} avoided,
connections, systems delivered, tariff, demand per customer and
customers per site. The difference metrics are renewable share, economic
and financial internal rates of return, and load factor. Inference on
ratios uses \(\ln r_{im}\), so that over- and under-delivery are treated
symmetrically; for capital cost the mean log ratio and the geometric
mean are also reported. Records that delivered nothing (\(r_{im}=0\))
are kept in medians, shares and sign tests, while log-scale statistics
use positive ratios and report the number of zeros.

For each metric the median is reported with two 95\%
percentile-bootstrap intervals (10,000 resamples), one resampling
records and one resampling countries
\cite{davison1997bootstrap, cameron2015cluster}. Paired Wilcoxon
signed-rank tests on \(\ln P\) against \(\ln A\) \cite{wilcoxon1945}
and exact sign tests are reported, with Holm adjustment across metrics.
Rows with fewer than 6 records are flagged as insufficient and those
with fewer than 15 as thin. The share of sites not fully operational is
estimated among sites of known status with a Clopper--Pearson interval
\cite{clopper1934}. Gaps are also tabulated by country, subregion,
archetype (technology, ownership and size class, with boundaries at 100
and 1,000 kW) and commissioning cohort (before 2015, 2015--2019 and from
2020).

Pre-specified robustness checks are original rather than revised
targets; the consumer price index instead of the deflator; exclusion of
values from secondary sources; functionality among commissioned or
cancelled sites, with and without the Indonesian grant programme;
exclusion of zero-delivery and diesel-dominated records; one value per
programme; and leave-one-country-out (Supplementary Table 4). As an
additional check, capital cost per unit of delivered output (installed
capacity, or connections where capacity is not reported) was also
compared with plan for the capital-cost records, outside the Holm
family. No values are imputed in the performance-gap analysis, so all results in this section are complete-case results.

\hypertarget{emissions-accounting}{%
\subsection*{Emissions accounting}\label{emissions-accounting}}

Realised and projected abatement are recomputed on a common basis,

\[E_{i}=L_{i}\,(f_{\mathrm{comb}}+f_{\mathrm{WTT}})-G_{i}\,f_{\mathrm{PV}}\,\frac{Y_{\mathrm{ref}}}{Y_{\mathrm{site}}}-\frac{B_{i}\,f_{\mathrm{batt}}}{T_{b}}, \tag{3}\]

where \(L_i\) is the diesel displaced in litres per year, taken as
reported or derived as \(G_i/\eta\) from renewable generation \(G_i\)
and generator efficiency \(\eta\) (3.4--4.1 kWh per litre).
\(f_{\mathrm{comb}}\) and \(f_{\mathrm{WTT}}\) are the combustion and
well-to-tank factors for diesel published by the UK Department for
Energy Security and Net Zero, and \(f_{\mathrm{PV}}\) is the life-cycle
factor of the International Energy Agency Photovoltaic Power Systems
Programme, rescaled to site yield. \(f_{\mathrm{batt}}\) is the embodied
emission factor of battery storage \(B_i\), spread over the replacement
interval \(T_b\); it is applied only to the representative system
because sites do not report battery replacement histories. Uncertainty
is propagated with 10,000 Monte Carlo draws from triangular
distributions over the sourced ranges.

\hypertarget{mechanisms-rq2}{%
\subsection*{Mechanisms}\label{mechanisms-rq2}}

\textbf{Documented mechanisms.} Every completion report or evaluation
was coded for the reasons for under- or over-performance that it states
explicitly, in nine classes, each with a locator. The share of
programmes citing each class is reported.

\textbf{Regression.} The outcome is the log composite output-delivery
ratio \(\ln\tilde r_i\), the median of record \(i\)'s output ratios:

\[\ln\tilde r_{i}=\alpha+\sum_{g\in\mathcal G}\mathbf x_{ig}^{\top}\boldsymbol\beta_{g}+\varepsilon_{i}. \tag{4}\]

The covariate groups \(\mathcal G\) are financing (grant share),
operating model (community, private or mixed against utility or
government), remoteness (log distance to the capital), technology
(hydropower against other) and controls (commissioning year and log
capacity). Estimation is by ordinary least squares with CR1 standard
errors clustered by country. Because clusters are few, p-values come
from the wild cluster restricted bootstrap with Webb six-point weights
(9,999 replications)
\cite{cameron2008bootstrap, mackinnon2017wild, webb2023wild}. A model
is treated as inferential only with at least 15 records and 10 clusters,
as thin with 5 or more clusters, and as descriptive otherwise. The
contribution of each group is its Shapley--Owen share of \(R^2\)
\cite{huettner2012shapley, owen2014sobol},

\[\phi_{g}=\sum_{S\subseteq\mathcal G\setminus\{g\}}\frac{|S|!\,(|\mathcal G|-|S|-1)!}{|\mathcal G|!}\left[R^{2}(S\cup\{g\})-R^{2}(S)\right],\qquad\sum_{g}\phi_{g}=R^{2}, \tag{5}\]

computed exactly over all subsets with 1,000-resample country-cluster
bootstrap intervals. Variance inflation factors are reported. Robustness
covers labelled imputation of missing covariates with missingness
indicators, leave-one-country-out, exclusion of secondary-source records
and two alternative outcomes (zero ratios floored at 0.05, and an
indicator of a ratio below 0.9). Cost of capital, realised demand and
hardware prices are reported for too few records to enter equation (4)
and are listed as not estimable rather than proxied.

\textbf{Structural decomposition.} The levelised cost of electricity
(LCOE) sold by a representative 250-kWp solar--battery mini grid serving
600 customers is

\[\mathrm{LCOE}=\frac{\mathrm{CRF}(w,N)\left[(1-g)K+\displaystyle\sum_{k:\,kT_{b}<N}\frac{s_{b}K}{(1+w)^{kT_{b}}}\right]+o\,n_{c}}{k_{p}\,Y\,\rho},\qquad \mathrm{CRF}(w,N)=\frac{w(1+w)^{N}}{(1+w)^{N}-1}, \tag{6}\]

where \(K=c\,k_p\) is capital cost (\(c\) per kWp, \(k_p\) peak
capacity), \(g\) the grant share, \(w\) the cost of capital, \(N\) the
design life, \(s_b\) the battery share of capital cost, \(T_b\) battery
life, \(o\) operating cost per customer, \(n_c\) the number of
customers, \(Y\) specific yield and \(\rho\) realised-to-planned demand
\cite{esmap2022minigrids}. The appraisal case uses a capital cost of
4,500 US dollars per kWp, full demand and a 7-year battery life; the
realised case uses 42\% demand (range 18--66\%), 5,700 US dollars per
kWp and a 3-year battery life, all from the documented records. The
difference is split among factors by Shapley values, as in equation (5)
with LCOE in place of \(R^2\). This is a counterfactual decomposition of
a cost identity, similar in spirit to an Oaxaca decomposition but not a
regression-based one \cite{oaxaca1973, shorrocks2013shapley}. The
realised demand range comes from Myanmar's national electrification
programme, the realised capital cost from Bangladeshi systems and the
battery life from ESMAP benchmarks. Uncertainty comes from 1,000 draws
of the realised-case values over their ranges.

\hypertarget{climate-risk-rq3}{%
\subsection*{Climate risk}\label{climate-risk-rq3}}

\textbf{Hazards.} 
All 69 sites with sourced coordinates are assessed for wind and heat, and the 57 sites located to island, settlement or subdistrict precision are also assessed for flooding. Cyclone tracks are taken from the International Best Track Archive for Climate Stewardship (IBTrACS) v04r01 for 1980 onwards \cite{knapp2010ibtracs, gahtan2024ibtracs}. Flood depths are the coastal and riverine inundation depths from the World Resources Institute Aqueduct Floods maps, at return periods of 10--250 years, for the historical period and 2050 under RCP4.5 and RCP8.5 \cite{ward2020aqueduct}. For consistency with the temperature data, these scenarios are treated as approximate equivalents of SSP2-4.5 and SSP5-8.5. Daily maximum temperature is taken from NEX-GDDP-CMIP6 for 1995--2014 and 2041--2060 \cite{thrasher2022nexgddp}.

\textbf{Wind field and fragility.} For each historical storm, the wind
at a site follows a modified Rankine profile,

\[V(r)=\begin{cases}V_{\max}, & r\le R_{\max},\\ V_{\max}\,(R_{\max}/r)^{b}, & r>R_{\max},\end{cases} \tag{7}\]

and is converted to a three-second gust with World Meteorological
Organization gust factors for exposure over sea or land. Component
failure follows lognormal fragility functions,

\[F_{c}(v)=\Phi\!\left(\frac{\ln(v/\theta_{c})}{\beta_{c}}\right), \tag{8}\]

for ground-mounted PV \cite{ceferino2023solar} and class 3 wood
distribution poles \cite{darestani2019poles}. Flood damage to
powerhouse equipment uses the Joint Research Centre depth--damage
functions \(D(h)\) for Asia, and the global function for the Pacific
\cite{huizinga2017jrc}. Annual loss as a share of capital is

\[\ell_{t}=r\Big[s_{\mathrm{PV}}F_{\mathrm{PV}}(v_{t})+s_{\mathrm{dist}}F_{\mathrm{pole}}(v_{t})+s_{\mathrm{eq}}\big\{1-(1-D(h^{c}_{t}))(1-D(h^{r}_{t}))\big\}\Big], \tag{9}\]

with capital-cost shares \(s_{\mathrm{PV}}\) = 11\%,
\(s_{\mathrm{dist}}\) = 18\% and \(s_{\mathrm{eq}}\) = 36\%
\cite{esmap2022minigrids} and a repair-cost ratio \(r\). A year is an
outage year if poles fail or flood damage to equipment exceeds a
threshold,

\[p^{\mathrm{out}}_{t}=1-\big(1-F_{\mathrm{pole}}(v_{t})\big)\big(1-\mathbb 1[D_{t}>0.25]\big). \tag{10}\]

\textbf{Simulation.} For each site, scenario and variant, 200 epistemic
parameter sets are drawn and each is simulated over 10,000 years (2
million site-years per site and scenario). Annual storm counts are
Poisson with the site's historical rate, gusts are resampled from the
site's history, and the annual maximum is applied; coastal and riverine
depths are drawn independently from the return-period curves by
log-linear interpolation in return period. Each epistemic draw resamples
the fragility medians (lognormal, \(\beta_u\) = 0.15), a dispersion
scale (0.80--1.25), the repair ratio (0.5--1) and the restoration time
per outage (triangular, 14--90 days, mode 35 days, from the Tonga
restoration after Cyclone Gita). For 2050, each draw samples warming
above 1995--2014 from the assessed ranges \cite{ipcc2021spm} and scales
the projected changes in cyclone frequency (-14\%, range -28 to 22\%)
and intensity (5\%, 1--10\%) at 2 \ensuremath{^\circ}C warming \cite{knutson2020tc}
linearly with warming. Common random numbers are used across variants
within a site and scenario.

\textbf{Outputs.} Expected annual damage is
\(\mathrm{EAD}=\mathbb E_{t}[\ell_{t}]\); expected lost service days are
\(\mathbb E_{t}[p^{\mathrm{out}}_{t}]\) multiplied by restoration days,
and unserved energy is lost days multiplied by daily output. The
risk-adjusted LCOE is

\[\mathrm{LCOE}^{\mathrm{risk}}=\frac{C_{\mathrm{ann}}+\mathrm{EAD}\cdot K}{k_{p}\,Y\,(1-\mathrm{days}/365)\,(1-|\gamma|\,\Delta T)}, \tag{11}\]

where \(C_{\mathrm{ann}}\) is the numerator of equation (6) and
\(\gamma\) = \ensuremath{-}0.00\% per \ensuremath{^\circ}C is the PV temperature coefficient. Results
are reported as P5, P50 and P95 across epistemic draws by site,
subregion and scenario. Aleatory variability is averaged within each
draw, and the annual loss at the 95th percentile is reported separately.

\textbf{Validation and sensitivity.} The wind--fragility chain was
checked against Cyclone Gita in 2018 at Nuku'alofa, Tonga, where the
modelled gust was 68.9 m s\textsuperscript{-}\textsuperscript{1}. Sensitivity variants are a pole curve
calibrated to Gita, flood depth taken as the maximum in a 3\ensuremath{\times}3-pixel
window, and a riverine future equal to the median of the five Aqueduct
climate models. Because Aqueduct's riverine baseline uses observed
rather than model forcing, the change in damage is also reported with
the highest-damage site excluded.

\hypertarget{policy-scenarios}{%
\subsection*{Policy scenarios}\label{policy-scenarios}}

Scenarios are applied to the representative system exposed to the
simulated hazards of each site, with every epistemic draw paired across
scenarios. The finance cases (a) are a commercial reference with a
weighted cost of capital of 10.7\%; the Asia--Pacific cost of capital
for solar PV (6.1\%; International Renewable Energy Agency \cite{irena2023financing});
the IDCOL structure with a 50\% grant and a 6\% loan; and a 1\%
multilateral loan \cite{steffen2020coc, agutu2022finance}. The
resilience cases (b) each carry a capital cost. Storm hardening
multiplies PV structural strength by 2.0 \cite{ceferino2023solar} at a
cost of 5\% of PV engineering, procurement and construction cost, which
is 16\% of system capital. Elevation raises powerhouse equipment to the
100-year flood depth at a cost of 5\% of equipment value (range 2--15\%,
an assumption). Parametric insurance carries a premium equal to 4.54
times expected damage (range 3.68--6.87), the 2023 ratio of
catastrophe-bond spread to expected loss. Case (c) combines (a) and (b).
The cost per tonne of CO\textsubscript{2} avoided against diesel generation is

\[c_{\mathrm{CO_{2}}}=\frac{(\mathrm{LCOE}^{\mathrm{risk}}-c_{\mathrm{diesel}})\,E_{\mathrm{del}}}{E_{\mathrm{abated}}}, \tag{12}\]

where \(c_{\mathrm{diesel}}\) is the sourced diesel generation cost.
Each metric is reported as P5, P50 and P95, with paired differences
against the reference, for all sites, by subregion and for the
highest-risk 10\% of sites.

\hypertarget{global-sensitivity-analysis}{%
\subsection*{Global sensitivity
analysis}\label{global-sensitivity-analysis}}

Variance-based Sobol indices \cite{saltelli2010variance},

\[S_{j}=\frac{\mathrm{Var}\big(\mathbb E[Y\mid X_{j}]\big)}{\mathrm{Var}(Y)},\qquad S_{Tj}=\frac{\mathbb E\big[\mathrm{Var}(Y\mid X_{-j})\big]}{\mathrm{Var}(Y)}, \tag{13}\]

and second-order indices \(S_{jk}\) were computed for risk-adjusted
LCOE, annual abatement and cost per tonne of CO\textsubscript{2} avoided, with 16 inputs
covering finance, demand, hardware, fragility, climate change, repair,
restoration and emission factors. Saltelli sampling with second-order
terms was used (SALib \cite{herman2017salib, iwanaga2022salib}). The
base sample size starts at 8,192 and doubles until every 95\% confidence
half-width of \(S_1\) and \(S_T\) falls below 0.05 (capped at 65,536);
the criterion was met at 8,192 (278,528 model runs per site). Hazard is
evaluated on common random numbers, and changes in storm frequency act
by thinning a Poisson process. The analysis was run for a
cyclone-exposed outer-island site in Tonga and for the site with the
highest flood damage, evaluated on its 2050 flood maps because no site
has non-zero flood damage at baseline.

\hypertarget{statistics-and-reproducibility}{%
\subsection*{Statistics and
reproducibility}\label{statistics-and-reproducibility}}

Medians carry percentile-bootstrap intervals, proportions carry exact
binomial intervals, regression coefficients carry CR1 intervals with
wild-bootstrap p-values, and simulation outputs carry P5--P95 ranges
across epistemic draws. 
Results were not selected on the basis of statistical significance; all
pre-specified outputs are reported, and p-values are interpreted
descriptively.
Imputation is used in one robustness model only, and every headline
estimate is a complete-case estimate. Parameters that are not project
data are taken from cited sources where these exist; otherwise they are
labelled assumptions with ranges that enter the Sobol analysis
(Supplementary Table 10).

The analysis was run in Python 3.13 with NumPy 2.5.3, pandas 3.0.5, SciPy 1.18.1, statsmodels 0.15.0, SALib 1.6.0 and Matplotlib 3.11.2, and the workflow was managed with Snakemake 9.27.0. All random numbers are derived from a single global seed (20261017) through independent per-task streams, so results do not depend on execution order or the number of parallel processes. A clean rebuild reproduced every Monte Carlo draw and Sobol index exactly. Unit tests cover currency and unit conversions, consistency of database totals, the capital recovery factor and LCOE, bounds on fragility functions and reproducibility of the simulations. The full software environment and code are available as described in Code availability.

\hypertarget{acknowledgements}{%
\section*{Acknowledgements}\label{acknowledgements}}

The authors acknowledge University of New South
Wales (UNSW) for providing the financial supports to
perform this research.

\renewcommand{\refname}{References}
\bibliographystyle{naturemag}  
\bibliography{ref}

\clearpage\singlespacing
\section*{Figure legends}
\textbf{Fig. 1 \textbar{} Community microgrid records and
tropical-cyclone exposure across Asia and the Pacific.} Mapped records
(n = 69 sites with sourced coordinates in 15 countries and territories).
Squares show the realised-to-planned capital-cost ratio (n = 7). Filled
circles show the median output-delivery ratio across a record's output
metrics (n = 17). Open circles are records without a planned--realised
pair (n = 45). Colour is the log\textsubscript{2} ratio; marker area scales with the
square root of installed or planned capacity. Grey hexagons show the
density of cyclone track points at hurricane force (at least 64 knots),
1980--2025. Data: project database; IBTrACS v04r01.

\begin{center}\includegraphics[width=\textwidth]{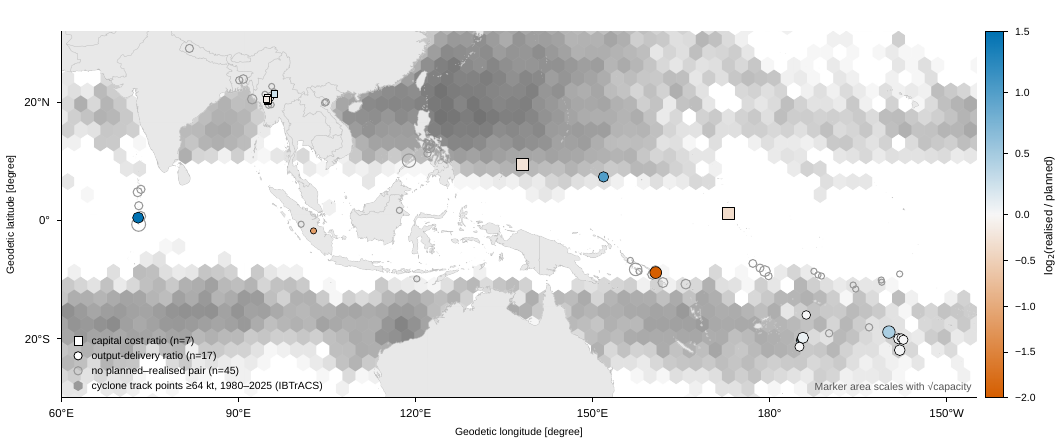}\end{center}

\textbf{Fig. 2 \textbar{} Realised against planned outcomes.}
\textbf{a}, Realised-to-planned ratios by metric for metrics with at
least three pairs (log scale). Dots are records (blue, sites; orange,
programmes), crosses are records that delivered nothing, shading is the
distribution of positive ratios and black bars are medians. Numbers give
records (countries). \textbf{b}, Planned and realised capital cost in
constant 2024 US dollars (n = 8 records, 4 countries); blue lines are
below plan and vermilion lines above. \textbf{c}, Completion delay in
months (n = 12 records, 7 countries); the vertical line is the median
(19.5 months). All values are complete cases; no imputation is used.

\begin{center}\includegraphics[width=\textwidth]{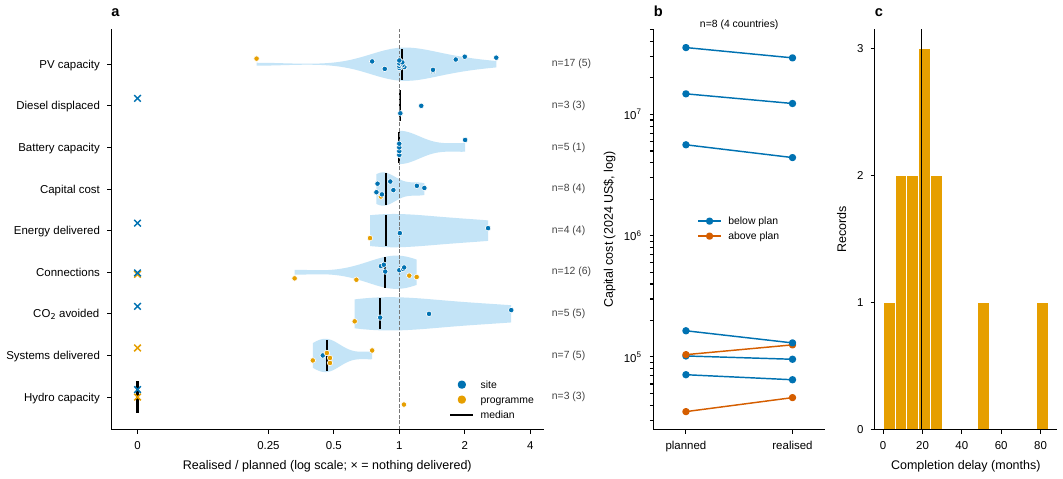}\end{center}

\textbf{Fig. 3 \textbar{} Mechanisms associated with the performance
gap.} \textbf{a}, Shapley--Owen decomposition of R\textsuperscript{2} for the regression
of the log output-delivery gap (n = 21 records, 6 countries, R\textsuperscript{2} = 0.69);
bars are point estimates and error bars are 95\% country-cluster
bootstrap intervals. \textbf{b}, Regression coefficients with CR1 95\%
confidence intervals; p\_wild is the wild cluster bootstrap p-value.
\textbf{c}, Shares of the rise in cost per kilowatt-hour sold attributed
to demand, capital cost and battery life in the representative-system
cost model (median and 95\% interval over 1,000 draws). \textbf{d},
Share of programmes whose evaluation cites each mechanism (n = 20
programmes); numbers are programme counts. Panels \textbf{a} and
\textbf{b} are complete-case and descriptive (see Extended Data Fig. 4).

\begin{center}\includegraphics[width=\textwidth]{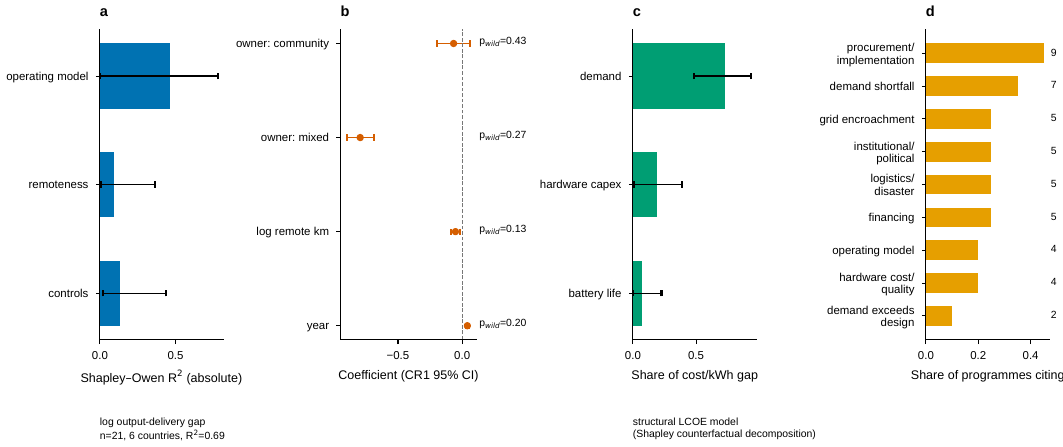}\end{center}

\textbf{Fig. 4 \textbar{} Modelled climate damage and lost service by
subregion.} \textbf{a}, Mean expected annual damage (EAD) across sites
as a percentage of capital per year at baseline (1995--2014) and in 2050
under SSP2-4.5 and SSP5-8.5. \textbf{b}, Mean expected lost service days
per year. \textbf{c}, Relative change in mean EAD from baseline to 2050.
Bars and points are medians across 200 epistemic draws, each simulated
over 10,000 years; error bars span the 5th to 95th percentiles. n = 69
sites in total (37 Pacific, 10 South Asia, 22 Southeast Asia). Flood
damage uses point flood depths; see Extended Data Fig. 7 for sensitivity
to flood-map resolution.

\begin{center}\includegraphics[width=\textwidth]{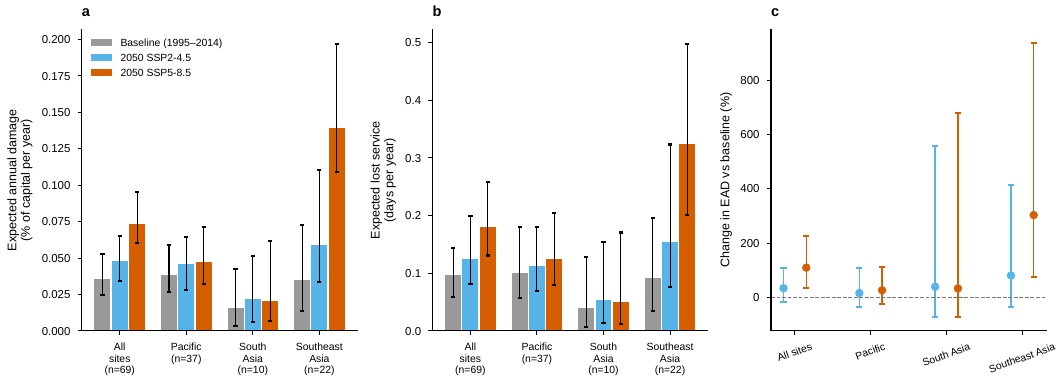}\end{center}

\textbf{Fig. 5 \textbar{} Finance and resilience scenarios in 2050 under
SSP5-8.5.} \textbf{a}, Risk-adjusted cost of electricity for the
representative system at all 69 sites under each scenario. \textbf{b},
Expected annual damage at the highest-risk 10\% of sites (n = 7).
\textbf{c}, Cost per tonne of CO\textsubscript{2} avoided relative to diesel generation
for all sites. Points are medians and bars span the 5th to 95th
percentiles across paired epistemic draws. Grey, commercial reference;
blue, (a) concessional finance; orange, (b) resilience measures; green,
(c) combined.

\begin{center}\includegraphics[width=\textwidth]{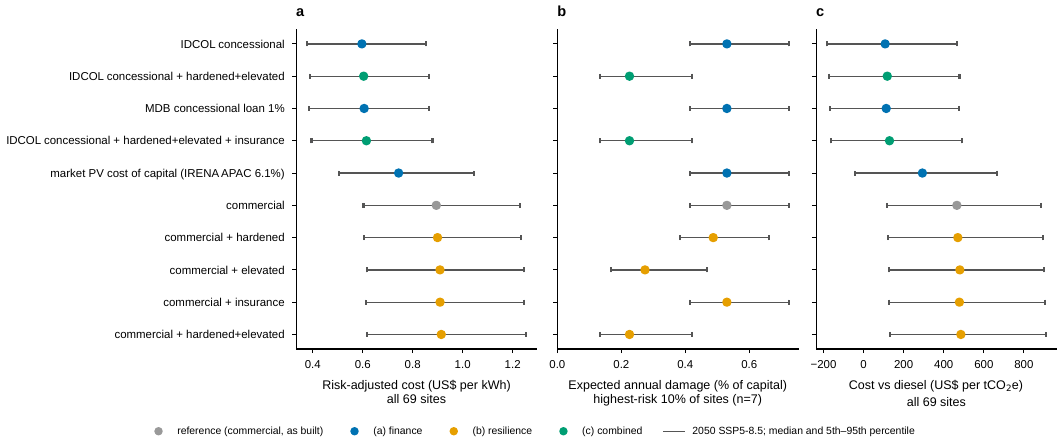}\end{center}

\textbf{Fig. 6 \textbar{} Global sensitivity of risk-adjusted cost,
abatement and abatement cost.} Total-order (bars, with 95\% confidence
intervals) and first-order (points) Sobol indices for the ten most
influential of 16 inputs at a cyclone-exposed outer-island site in Tonga
(\textbf{a}--\textbf{c}) and at the site with the highest flood damage,
evaluated on its 2050 SSP5-8.5 flood maps (\textbf{d}--\textbf{f}). Base
sample N = 8,192 (278,528 model runs per site); every confidence
half-width is below 0.031. The annotation in each panel shows the largest absolute second-order Sobol index and the pair of inputs involved.

\begin{center}\includegraphics[width=\textwidth]{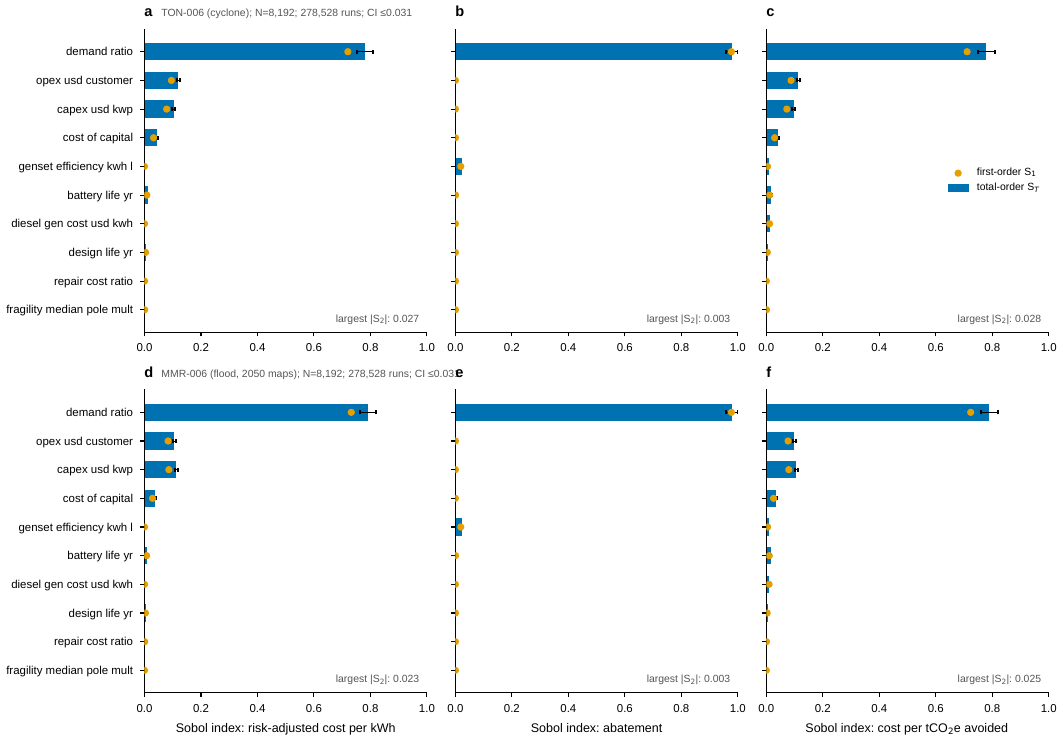}\end{center}

\clearpage\section*{Extended Data figure legends}
\textbf{Extended Data Fig. 1 \textbar{} Data coverage.} \textbf{a},
Share of records in each country that report each field; labels give the
number of records. \textbf{b}, Number of planned--realised pairs per
metric (n = 82 pairs in total; maximum 18 for one metric).

\textbf{Extended Data Fig. 2 \textbar{} Robustness of the
performance-gap medians.} Medians of the realised-to-planned ratio for
systems delivered (\textbf{a}), capital cost (\textbf{b}), connections
(\textbf{c}) and installed PV capacity (\textbf{d}) under each
pre-specified check, with record and country-cluster bootstrap 95\%
confidence intervals for the primary estimate and the range across
leave-one-country-out samples. n is shown for each row.

\textbf{Extended Data Fig. 3 \textbar{} Output-delivery ratios by
group.} Median output-delivery ratio per record by subregion
(\textbf{a}), technology (\textbf{b}), ownership (\textbf{c}), size
class (\textbf{d}) and commissioning cohort (\textbf{e}). Dots are
records, bars are group medians and numbers give records per group.
Groups with fewer than 6 records are descriptive only.

\textbf{Extended Data Fig. 4 \textbar{} Regression diagnostics.}
\textbf{a}, Coefficients (CR1 95\% confidence intervals) for the main
complete-case model (M2), the alternative outcome with zeros floored at
0.05 (A1) and the model with labelled imputation and missingness
indicators (R1; n = 34 records, 11 countries). \textbf{b}, Coefficients
when each country is left out in turn (dots) against the full-sample
estimate (bars). \textbf{c}, Variance inflation factors.

\textbf{Extended Data Fig. 5 \textbar{} Expected annual damage by
hazard.} \textbf{a}, Wind and flood contributions to EAD (median across
epistemic draws) for the 20 highest-damage sites in 2050 under
SSP5-8.5, at baseline and in 2050. \textbf{b}, Mean wind and flood EAD
by subregion at baseline and in 2050 under SSP2-4.5 and SSP5-8.5.

\textbf{Extended Data Fig. 6 \textbar{} Fragility and depth--damage
functions.} \textbf{a}, Wind fragility of ground-mounted PV and of class
three wood distribution poles, with the pole curve calibrated to Cyclone
Gita (sensitivity only); the dotted line marks the modelled gust at
Nuku'alofa (68.9 m s\textsuperscript{-}\textsuperscript{1}). \textbf{b}, Joint Research Centre depth--damage
functions for industrial equipment (Asia, and global for Pacific sites).

\textbf{Extended Data Fig. 7 \textbar{} Sensitivity of expected annual
damage to hazard-model choices and resilience measures.} Mean of site
EAD medians (n = 69 sites) by scenario for the as-built system, the
Gita-calibrated pole curve, the multi-model median riverine projection,
flood depths from a 3\ensuremath{\times}3-pixel maximum, and the resilience variants.

\textbf{Extended Data Fig. 8 \textbar{} Convergence of Sobol indices.}
Total-order indices of the five most influential inputs for
risk-adjusted cost (\textbf{a}) and abatement (\textbf{b}) at the
cyclone-exposed site, against base sample size N; error bars are 95\%
confidence intervals. The largest N is the sample used for Fig. 6.

\textbf{Extended Data Fig. 9 \textbar{} Scenario results by subregion
and climate.} Risk-adjusted cost of electricity (median and 5th--95th
percentiles) for selected finance and resilience scenarios at baseline
and in 2050 under SSP2-4.5 and SSP5-8.5, for all sites (\textbf{a}),
each subregion (\textbf{b}--\textbf{d}) and the highest-risk 10\% of
sites (\textbf{e}). n is shown above each panel.

\end{document}